\documentclass[aps,pra,twocolumn,superscriptaddress]{revtex4-2}

\usepackage{placeins}
\usepackage{amsmath,amssymb}
\usepackage{graphicx}
\usepackage{dcolumn}
\usepackage{bm}
\usepackage{xcolor}
\usepackage{booktabs}
\usepackage{multirow}
\usepackage{threeparttable}
\usepackage[colorlinks=true,citecolor=blue,linkcolor=blue,urlcolor=blue]{hyperref}

\newcommand{\PuHCI}[0]{Pu$^{11+}$}

\begin{document}

\title{A promising highly charged ion clock based on an orbital crossing in plutonium}

\author{Anastasia Borschevsky}
\affiliation{Van Swinderen Institute for Particle Physics and Gravity, University of Groningen, 9747 AG Groningen, The Netherlands}

\author{I.~Agustín Aucar}
\affiliation{Instituto de Modelado e Innovación Tecnológica (UNNE-CONICET), Universidad Nacional del Nordeste, W3404AAS Corrientes, Argentina}

\author{Ephraim Eliav}
\affiliation{School of Chemistry, Tel Aviv University, 6997801 Tel Aviv, Israel}

\author{Julian C.~Berengut}
\affiliation{School of Physics, University of New South Wales, Sydney, New South Wales 2052, Australia}

\date{11 December 2026}

\begin{abstract}
We propose a highly charged ion optical clock based on the $5f_{5/2}$--$6p_{3/2}$ orbital crossing in Pu$^{11+}$. Using state-of-the-art atomic theory, we predict a narrow clock transition at 1012~nm and a logic transition at 637~nm, and investigate various possible sources of systematic effects. We also propose a scheme for identifying the clock transition using extreme-ultraviolet spectroscopy in an electron-beam ion trap. Simple electronic structure, availability of long-lived spin-zero isotopes, and low sensitivity to external perturbations, combined with enhanced sensitivity to variations in the fine-structure constant and violations of local Lorentz invariance, make Pu$^{11+}$ a particularly promising candidate for a high-precision optical clock and for searches for physics beyond the Standard Model.
\end{abstract}

\maketitle

\section{Introduction}

Optical clocks based on highly charged ions (HCIs) offer a promising alternative to clocks based on neutral and singly charged species. Due to their compactness, HCIs are significantly less sensitive to external fields and perturbations than neutral systems, leading to reduced systematic uncertainties~\cite{kozlov18rmp}. The first realization of an HCI optical atomic clock was recently reported~\cite{KinSpiMic22}. This clock is based on the $^2 P_{1/2} \rightarrow {} ^2P_{3/2}$ magnetic-dipole (M1) fine-structure transition in Ar$^{13+}$; its systematic frequency uncertainty is on the order of $10^{-17}$, which is already comparable to that of current state-of-the-art optical clocks. Future clocks using other HCI species, with longer excited-state lifetimes, will greatly improve the precision, making these clocks competitive with the best available atomic clocks~\cite{KinSpiMic22,ChePorFil25}.

Beyond their diverse metrological applications, HCIs exhibit strong relativistic effects that can substantially enhance their sensitivity to new physics. Accordingly, HCIs have been proposed for searches for variations of the fine-structure constant $\alpha$~\cite{BerDzuFla10,BerDzuFla11,BerDzuFla12,YuSahSuo23}, tests of Lorentz invariance~\cite{ShaOzeSaf18}, and strong-field tests of bound-state QED~\cite{kozlov18rmp}.

Electronic transitions in HCIs tend to have very high frequencies, in the extreme ultraviolet (EUV) range or higher, out of the range of conventional laser spectroscopy. However, two types of HCIs can be suitable for optical clock applications. The first are HCIs with convenient M1 transitions in the optical range between the fine- or the hyperfine-structure sublevels~\cite{schiller07prl,YuSah13,YudTaiDer14}, while the second are HCIs that benefit from serendipitous orbital crossings between nearly degenerate configurations, where the transition frequencies also fall in the optical range~\cite{BerDzuFla10,BerDzuFla12}. The latter, in particular, are excellent candidates for searches for variations of fundamental constants, since the two levels involved in the clock transition belong to different electronic configurations and therefore exhibit different dependence on $\alpha$. The relative sensitivity of the transition energy to variations in $\alpha$ is quantified by the sensitivity coefficient $q$, which scales as~\cite{BerDzuFla10,BerDzuFla12}
\begin{equation}\label{eq:K}
q \sim Z^2 (Z_i +1)^2 ,
\end{equation}
where $Z$ is the atomic number and $Z_i$ is the ionic charge. This scaling suggests that optical transitions in heavy HCIs can exhibit sensitivities up to two orders of magnitude larger than those of transitions in neutral atoms or singly charged ions.

So far, the HCI optical transitions proposed for clocks and (theoretically or experimentally) investigated in some detail are based on the following configuration crossings: $5s - 4f$ (Nd$^{13+}$ and Sm$^{15+}$~\cite{BerDzuFla10,DzuDerFla12}, Ir$^{17^+}$~\cite{BerDzuFla11,WinCreBek15}, Ho$^{14+}$~\cite{DzuFlaKat15}, and Os$^{16+}$~\cite{RehSajLak25}), $4f - 5p_{1/2}$ (Pr$^{9+}$~\cite{BekBorHar19}, Nd$^{9+}$~\cite{YuPanChe22}, Pr$^{10+}$~\cite{PorCheSaf24}, and Hf$^{12+}$~\cite{AllDzuFla26}), $5f-6p_{1/2}$ (Cf$^{15+}$, Cf$^{16+}$, and Cf$^{17+}$~\cite{BerDzuFla12a,DzuSafSaf15,PorSafSaf20}), and crossings between different fine-structure states~\cite{YuSah24}. Optical spectroscopy on Pr$^{9+}$ using the Heidelberg electron-beam ion trap (EBIT) provided the first experimental validation of such level crossings~\cite{BekBorHar19}.

\begin{figure}[t]
\includegraphics[width=0.45\textwidth]{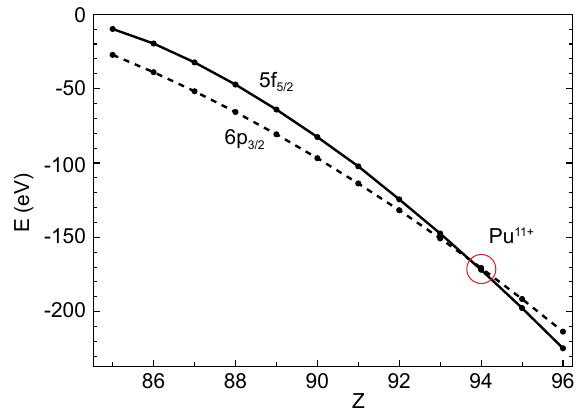}
\caption{Calculated energies of the $5f_{5/2}$ (solid) and $6p_{3/2}$ (dashed) levels along the bismuth ($N=83$) isoelectronic sequence. Pu ($Z=94$) is the first element where $5f_{5/2}$ is more tightly bound than the $6p_{3/2}$ level.}
\label{fig:crossing}
\end{figure}

In this work, we propose an optical clock based on a low-lying transition arising from the $5f$--$6p_{3/2}$ configuration crossing in Pu$^{11+}$ (see Fig.~\ref{fig:crossing}). This crossing was identified in Ref.~\cite{BerDzuFla12a}, but was not further investigated due to its lower sensitivity to new physics compared with the $5f$--$6p_{1/2}$ crossing in californium HCIs. A recent theoretical study surveyed heavy actinide ions, from U to Es, across different charge states and identified several promising transitions with high sensitivity to variations in fundamental constants~\cite{DzuFla24}. Pu$^{11+}$ was among the systems investigated, and its sensitivity to variations in $\alpha$ was confirmed. 

We have performed high-accuracy theoretical investigations of the Pu$^{11+}$ ion to determine the frequency and the lifetimes of the clock and the logic transitions, the size of the various systematic effects that affect the accuracy and stability of the optical clock, and its sensitivity to variation of fundamental constants and Lorentz invariance violation. Our study demonstrates that Pu$^{11+}$ offers an outstanding combination of properties that closely match the criteria for high-performance HCI optical clocks established by Kozlov et al.~\cite{kozlov18rmp}. The predicted clock transition wavelength of 1020~nm is readily accessible with conventional laser technology. The clock-state lifetime of $\tau=37$~s substantially exceeds the recommended minimum of 1~s, yielding an intrinsic quality factor of $Q=2\pi\nu\tau=6.8\times10^{16}$, comparable to that of the state-of-the-art Al$^+$ optical clock transition. The simple, single-valence-electron structure and the availability of a closed-cycle logic transition with a lifetime of 20~ms facilitate experimental implementation, while the availability of long-lived spin-zero isotopes ($^{242}$Pu and $^{244}$Pu) eliminates hyperfine structure and the associated contributions to the quadratic Zeeman shift. Combined with its enhanced sensitivity to variation of the fine-structure constant and violation of local Lorentz invariance, these experimental advantages make Pu$^{11+}$ an exceptional candidate for next-generation optical clocks targeting fundamental physics.

\section{Electronic structure}

We used two complementary high-accuracy methods in this work: the relativistic multireference Fock-space coupled-cluster (FSCC) method, described in detail in Refs.~\cite{EliKalIsh94, EliKalIsh94_2, EliKalIsh98, PasEliRei26} and implemented in the TRAF-3C~\cite{TRAFS-3C} and DIRAC~\cite{DIRAC25,dirac-paper} programs; and the configuration-interaction approach combined with many-body perturbation theory (CI+MBPT), implemented in the AMBiT code~\cite{kahl19a}.

\subsection{FSCC calculations}

The relativistic FSCC calculations of the transition energies and the ionization potential (IP) were carried out within the framework of the Dirac--Coulomb--Breit (DCB) Hamiltonian. We started by solving the relativistic Hartree--Fock (HF) equations and correlating the closed-shell reference state for Pu$^{12+}$, which corresponds to the relativistically closed-shell 6$p_{1/2}^2$ configuration. In the coupled-cluster procedure, a single electron was added to this closed-shell reference state and the appropriate coupled-cluster equations were solved iteratively. To capture the states of interest, this valence electron was allowed to occupy the $5f$ and $6p_{3/2}$ orbitals.

The uncontracted universal basis set~\cite{MalSilIsh93} was used, consisting of even-tempered Gaussian-type orbitals, with exponents given by
\begin{eqnarray}
\xi _{n} &=&\gamma \delta ^{(n-1)},\text{ \ \ }\gamma =106\ 111\ 395.371\ 615 , \nonumber \\
\delta  &=& 0.486\ 752\ 256\ 286 \ .
\label{eqUniversal}
\end{eqnarray}

The basis set used in the current calculations consists of 37 \textit{s} (\textit{n}=1--37), 31 \textit{p} (\textit{n}=5--35), 26 \textit{d} (\textit{n}=9--34), 21 \textit{f} (\textit{n}=13--33), 16 \textit{g} (\textit{n}=17--32), 11 \textit{h} (\textit{n}=21--31), and 6 \textit{i} (\textit{n}=25--30) functions. The outer 64 electrons were correlated, while virtual orbitals with energies above 200~$E_\mathrm{h}$ were excluded (where $E_\mathrm{h} = \alpha^2m_\mathrm{e}c^2$ is the Hartree energy). We have tested the effect of the high angular momentum basis functions on the calculated transition energies; these results are shown in Table~\ref{tab:calculated_energies_FSCC_basis}. The effect of the $i$ function on the energy of the $6p_{1/2}^2\,6p_{3/2}\,{}^2P_{3/2}^\mathrm{o}$ level is almost 1000 cm$^{-1}$, i.e., more than 10\%, because the ground and the excited states belong to different configurations. At the same time, these functions have a negligible effect on the $6p_{1/2}^2\,5f_{7/2}\,{}^2F_{7/2}^\mathrm{o}$ level that belongs to the same configuration as the ground state. The effect of the $k$ function is significantly smaller, and we can thus assume that these calculations are converged with respect to the basis set.

\begin{table}[t]
\caption{FSCC-calculated excitation energies and IP, in cm$^{-1}$, of Pu$^{11+}$, obtained with the DCB Hamiltonian and basis sets of increasing quality: $A$ ($37s31p26d21f16g11h$), $B$ ($37s31p26d21f16g11h6i$), and $C$ ($37s31p26d21f16g11h6i4k$).}
\label{tab:calculated_energies_FSCC_basis}
\centering
\begin{ruledtabular}
\begin{tabular}{llccc}
Configuration & State & Basis $A$ & Basis $B$ & Basis $C$ \\
\hline
\noalign{\vskip 0.5ex}
$[\mathrm{Hg}]\,6p_{1/2}^2\,5f_{5/2}$ & $^2F_{5/2}^\mathrm{o}$ & \phantom{000000}0 & \phantom{000000}0 & \phantom{000000}0 \\[0.5ex]
$[\mathrm{Hg}]\,6p_{1/2}^2\,6p_{3/2}$ & $^2P_{3/2}^\mathrm{o}$ & \phantom{000}8608 & \phantom{000}9499 & \phantom{000}9563 \\[0.5ex]
$[\mathrm{Hg}]\,6p_{1/2}^2\,5f_{7/2}$ & $^2F_{7/2}^\mathrm{o}$ & \phantom{00}15678 & \phantom{00}15671 & \phantom{00}15661 \\[1.5ex]
IP & & 1378027 & 1379114  & 1379274 \\
\end{tabular}
\end{ruledtabular}
\end{table}

The QED corrections were calculated using the model Lamb shift operator (MLSO) of Shabaev and co-workers as implemented in the QEDMOD program~\cite{ShaTupYer13}. This model Hamiltonian includes the Uehling potential and an approximate Wichmann--Kroll contribution to vacuum polarization (VP)~\cite{BLOMQVIST197295}, as well as local and nonlocal operators describing the self-energy (SE), the self-energy--vacuum-polarization cross terms (SEVP), and higher-order QED contributions~\cite{ShaTupYer13}. The implementation of the MLSO formalism in the TRAF-3C atomic structure package~\cite{TRAFS-3C} enables the calculation of VP and SE contributions beyond the usual mean-field approximation, namely at the FSCC level. As shown in Table~\ref{tab:fscc_calculated_energies_breit_qed}, the Breit contribution to the clock-transition energy is substantial, reaching approximately 1700 cm$^{-1}$, compared with only 400 cm$^{-1}$ for the $f_{7/2}$ state. This can be attributed to the different orbital character of the $5f_{5/2}$ ground state and the $6p_{3/2}$ clock state, resulting in significantly different Breit corrections, and thus a large effect on the energy difference.

\begin{table}[t]
\caption{FSCC-calculated excitation energies and IP, in cm$^{-1}$, of Pu$^{11+}$ using the DC, DCB, and DCB+QED Hamiltonians. The calculations were performed with the $37s31p26d21f16g11h6i$ ($B$) basis set.}
\label{tab:fscc_calculated_energies_breit_qed}
\centering
\begin{ruledtabular}
\begin{tabular}{llcccc}
Configuration & State & DC & DCB & DCB+QED \\
\hline
\noalign{\vskip 0.5ex}
$[\mathrm{Hg}]\,6p_{1/2}^2\,5f_{5/2}$ & $^2F_{5/2}^\mathrm{o}$ & \phantom{0000}0 & \phantom{0000}0 & \phantom{0000}0 \\[0.5ex]
$[\mathrm{Hg}]\,6p_{1/2}^2\,6p_{3/2}$ & $^2P_{3/2}^\mathrm{o}$ & \phantom{0}7778 & \phantom{0}9499 & \phantom{0}9880 \\[0.5ex]
$[\mathrm{Hg}]\,6p_{1/2}^2\,5f_{7/2}$ & $^2F_{7/2}^\mathrm{o}$ & 16080 & 15671 & 15710 \\[1.5ex]
IP & & 1378378 & 1379114 & 1379434 \\
\end{tabular}
\end{ruledtabular}
\end{table}

Static dipole polarizabilities, electric quadrupole moments, and magnetic $g$ factors were obtained with the finite-field approach~\cite{Mon77} within the FSCC framework. Because TRAF-3C does not support external
fields, these calculations were performed with the DIRAC-25.0 program package~\cite{DIRAC25,dirac-paper}. A perturbation strength of $10^{-4}$~a.u.\ was used throughout, and the energy
derivatives were evaluated by central finite differences. Electric quadrupole moments were computed with the $\Theta_{zz}$ operator implemented in DIRAC-25.0; its definition and FSCC implementation are given in the \href{<URL-of-SM>}{Supplemental Material}. Magnetic $g$ factors were obtained from the Zeeman interaction $H_\mathrm{Z} = -(ec/2)\,B\,(\boldsymbol{\alpha}\times\mathbf{r}_\mathrm{GO})_z$ for a magnetic field $B$ along $z$, where $c$ is the speed of light in vacuum, $\boldsymbol{\alpha}$ is the vector of $4 \times 4$ Dirac matrices, and $\mathbf{r}_\mathrm{GO}$ is the electron position relative to the gauge origin, here placed at the center of the nucleus. Since this operator is antisymmetric under time reversal, it cannot be included at the Hartree--Fock level, where Kramers symmetry is imposed. The SCF calculation was therefore performed for the unperturbed closed-shell reference, and $H_Z$ was added to the Hamiltonian only at the FSCC
stage, in the $(0,1)$ sector, so that orbital relaxation enters solely
through the single-excitation amplitudes. 
With $E_\mathrm{Z} = g_J\,\mu_\mathrm{B}\,B\,M_J$,
\begin{equation}
g_J = \frac{1}{\mu_\mathrm{B} M_J}\,\frac{\partial E_{M_J}}{\partial B},
\end{equation}
where $\mu_\mathrm{B} = e\hbar/2m_\mathrm{e}$ is the Bohr magneton and
$E_{M_J}(B)$ is the FSCC energy of the $M_J$ component of the level.

The calculations employed the four-component Dirac--Coulomb (DC) Hamiltonian and the FSCC method~\cite{VisEliKal01}, together with the singly augmented Dyall's relativistic uncontracted valence quadruple-$\zeta$ basis set (s-aug-dyall.v4z)~\cite{dyall2007relativisticB,dyall2016relativistic}. A total of 36 electrons were correlated, and the virtual orbital space was restricted by an energy cutoff of $30 \, E_\mathrm{h}$. The model space comprised 18 orbitals, allowing the valence electrons to occupy the relevant $5f$ and $6p_{3/2}$ orbitals. Breit interactions were not included, as the corresponding integrals are not implemented in DIRAC.

\subsection{CI+MBPT calculations}

Our CI+MBPT calculations were performed using the AMBiT code (see~Ref.~\cite{kahl19a} and references therein for a complete description of the method and its implementation). Here, we present details relevant to the current system and its particular complexities. We began by solving the HF equations for the relativistically closed-shell configuration $6p_{1/2}^2$, as was done in the FSCC calculations. QED effects were included using the Flambaum--Ginges radiative potential~\cite{flambaum05pra}. A basis set was then formed by diagonalizing a set of B-splines over the HF operator. Using the particle-hole CI+MBPT formalism~\cite{berengut16pra}, we freeze the core orbitals up to the $5d^{10}$ shell and allow single and double excitations from the core $6s^2$ and $6p_{1/2}^2$ sub-shells, along with excitations of the valence electron, in CI. We find that a valence basis of $20spdfg$ sufficiently saturates the CI space.

Core-valence correlations with the frozen orbitals are included at second order in MBPT by modifying one-body and two-body integrals in CI, and the addition of an effective three-body operator to the Hamiltonian~\cite{dzuba96pra}. Table~\ref{tab:CI+MBPT_energies} shows the resulting level energies with respect to the ground state, separated into various contributions. We see that MBPT has a large effect on the energies, and inclusion of the $6s$ shell into the valence hole space (as opposed to correlating this shell at second-order MBPT) makes a rather large difference too. We found that including higher partial waves ($k,l,\ldots$) in the virtual space also had a significant effect. We accounted for the remaining contributions by extrapolating the sequence to an approximate geometric series.

The sensitivity of a transition with frequency $\omega$ to variations in $\alpha$ is usually characterized by the sensitivity coefficient $q$, defined as
\begin{equation}\label{eq:placeholder_label}
\omega = \omega_{0} + q \,x ,
\end{equation}
where $\omega_{0}$ is the frequency at the present-day value of the fine-structure constant $\alpha_0$, and $x=(\alpha/\alpha_0)^2-1$. The relative sensitivity $K$ (see Eq.~\eqref{eq:K}) is related to $q$ through $K=2q/\omega_0$.
The $q$ values were calculated within the finite-field approach by performing the energy calculations with different values of $\alpha$ and obtaining the derivative numerically. 

The sensitivity of the transitions to violation of invariance under local Lorentz transformations is given by the reduced matrix element of $T^{(2)}$, defined by
\begin{equation}\label{eq:T2}
T_0^{(2)} = c \, \gamma_0 \left( \boldsymbol{\gamma}\cdot\mathbf{p} - 3 \gamma_z p_z \right),
\end{equation}
where $\gamma_0$ and $\boldsymbol{\gamma}$ are the time and spatial components, respectively, of the $4 \times 4$ Dirac matrices, and $\mathbf{p}$ is the momentum of a bound electron. The reduced matrix elements \(\langle J \| T^{(2)} \| J \rangle\) were calculated as expectation values for the wave function of the states of interest obtained in the diagonalization of the CI matrix. The same procedure was applied to the calculations of the electromagnetic transition matrix elements used to obtain the lifetimes of the excited states, the electric quadrupole moments, and the magnetic $g$ factors.

\begin{table}[t]
\caption{Level energies (cm$^{-1}$) relative to the $6p_{1/2}^2 \, 5f_{5/2}$ ground state, calculated with CI+MBPT approach.}
\label{tab:CI+MBPT_energies}
\begin{ruledtabular}
\begin{tabular}{lcc}
& \multicolumn{2}{c}{State} \\
& $6p_{1/2}^2 \, 6p_{3/2}$ & $6p_{1/2}^2 \, 5f_{7/2}$ \\
\hline
\noalign{\vskip 0.5ex}
CI $20spdfg$, including $6p_{1/2}$ holes & \phantom{0}1901 & 15144 \\
\quad + MBPT $30spdfghi$                 & \phantom{0}8588 & 16157 \\
\quad + $6s$ holes                       & \phantom{0}7635 & 16200 \\
\quad + Breit + QED                      & \phantom{0}9332 & 15786 \\
\quad + MBPT extrapolation               & 10338           & 15772 \\
\end{tabular}
\end{ruledtabular}
\end{table}

\subsection{Transition energies}

Table~\ref{tab:energies} presents the calculated energies and lifetimes of the lowest-lying levels of Pu$^{11+}$. For comparison, we also include the energies reported in Ref.~\cite{DzuFla24}, obtained using a combination of the linearized single-double coupled cluster (SD) and configuration interaction (CI) methods, with a perturbative treatment of high-energy configurations (CIPT)~\cite{Dzu14}. Overall, we find satisfactory agreement between our FSCC and CI+MBPT results.

\begin{table}[t]
\caption{Calculated excitation energies (cm$^{-1}$) and lifetimes ($\tau$) of the lowest-lying levels of Pu$^{11+}$, obtained using the FSCC and CI+MBPT methods, compared with values from Ref.~\cite{DzuFla24}.}
\label{tab:energies}
\centering
\begin{ruledtabular}
\begin{tabular}{llcccc}
Configuration & State & FSCC & CI+MBPT & Ref.~\cite{DzuFla24} & $\tau$ \\
\hline
\noalign{\vskip 0.5ex}
$[\mathrm{Hg}]\,6p_{1/2}^2\,5f_{5/2}$ & $^2F_{5/2}^\mathrm{o}$ & \phantom{0000}0 & \phantom{0000}0 & \phantom{0000}0 & -- \\[0.5ex]
$[\mathrm{Hg}]\,6p_{1/2}^2\,6p_{3/2}$ & $^2P_{3/2}^\mathrm{o}$ & \phantom{0}9880 & 10338  & \phantom{0}6845 & 37\,s\phantom{m} \\[0.5ex]
$[\mathrm{Hg}]\,6p_{1/2}^2\,5f_{7/2}$ & $^2F_{7/2}^\mathrm{o}$ & 15710 & 15772 & 16060 & 20\,ms \\
\end{tabular}
\end{ruledtabular}
\end{table}

The low-lying electronic structure of Pu$^{11+}$ is relatively simple, comprising a $5f\,{}^2\!F_{5/2}$ ground state, a $6p\,{}^2\!P_{3/2}$ clock state, and a $5f\,{}^2\!F_{7/2}$ logic state, with no other levels in their vicinity. Using the FSCC excitation energies, the clock transition has a vacuum wavelength of 1012~nm and a calculated lifetime of 37~s. The logic transition lies at 637~nm and has a much shorter lifetime, making it accessible with conventional laser systems. The estimated decay rate from the logic state to the clock state is approximately $10^{-4}$ s$^{-1}$, corresponding to a branching ratio of about 1:200000 for decay to the clock state relative to decay to the ground state. Thus, the logic transition is effectively closed, with population leakage into the clock state strongly suppressed during repeated interrogation cycles.

\section{Systematic effects}

\subsection{Stark and blackbody radiation shifts}

Table~\ref{tab:systematics} presents the calculated polarizability of the states considered in this work. The differential DC Stark energy shift, $\Delta E_\textrm{Stark}= -\Delta \alpha \; \mathcal{E}^2/2$, depends on the differential polarizability of the clock transition $\Delta \alpha$ and the strength of the typical residual electric field, $\mathcal{E}$.
The fractional frequency shift of the clock transition, $\nu_0$~\cite{DerDzuFla12}, in turn, is given by
\begin{equation}\label{eq:fractional_stark_shift}
\frac{\Delta\nu_{\mathrm{Stark}}}{\nu_0} = -\frac{\Delta\alpha \; \mathcal{E}^2}{2h\nu_0}.
\end{equation}
The differential scalar polarizability of the clock transition in Pu$^{11+}$ is small, $\Delta\alpha = 0.14 \, a_0^3$,  resulting in a negligible fractional dc Stark shift of $3.7\times10^{-22}$ for a representative residual static electric field of $\mathcal E$=10~V/m~\cite{DerDzuFla12}. The small differential static polarizability also suggests a reduced sensitivity of the clock transition to light shifts induced by the probe and cooling lasers.

We also use the calculated $\Delta \alpha$ to evaluate the blackbody radiation (BBR) shift, which is the shift of the clock energy levels due to the interaction of thermal photons with the atom. The fractional shift of the clock transition is given by~\cite{PorSafSaf20}
\begin{equation}
\frac{\Delta \nu_{\mathrm{BBR}}}{\nu_{\mathrm{clock}}}   \approx  -\frac{\pi^2}{15c^3 \hbar^4} \frac{\Delta \alpha}{\nu_{clock}}(k_BT)^4 ,
\end{equation}
where $\Delta \alpha$ is the difference in the polarizability between the ground and the excited states involved in the transition. In our case, we obtain
\begin{equation}
\frac{\Delta \nu_{\mathrm{BBR}}}{\nu_{\mathrm{clock}}} = 4.1\times 10^{-18}\,\left( \frac{T}{300\,\textrm{K}} \right)^4 .
\end{equation}
While current high-precision HCI clocks operate at cryogenic temperatures and are not limited by the BBR shift, we find that even at room temperature a \PuHCI\ clock would be very insensitive to temperature fluctuations.

\subsection{Quadrupole shifts}

The electric quadrupole shift of the transition, caused by the gradient of the applied electric field along the $z$ direction, is given by $\Delta E_{\Theta} = -\Delta \Theta \; \mathcal{E}_{zz}/2$ and can be a major source of systematic uncertainty in atomic clocks~\cite{Ita00}. Here, $\mathcal{E}_{zz}$ denotes the $zz$ component of the electric-field gradient tensor, defined as $\mathcal{E}_{ij} = \partial \mathcal{E}_i/\partial x_j$, where $\mathcal{E}_i$ is the $i$th Cartesian component of the electric field and $x_j$ is the $j$th Cartesian coordinate. The quantity $\Delta \Theta$ is the difference between the quadrupole moments of the upper and lower levels involved in the clock transition (see Table~\ref{tab:systematics}). Since both states considered here have $J > 1/2$, this contribution does not vanish. However, the electric quadrupole shift can be canceled by appropriately averaging the frequencies of different Zeeman components of the clock transition or by averaging measurements performed with three mutually orthogonal orientations of the quantization magnetic field~\cite{DubMadZho13}.

\begin{table*}[htb]
\centering
\caption{Calculated electric quadrupole moments ($\Theta$, $e\,a_0^2$), static dipole polarizabilities ($\alpha$, $a_0^3$), and magnetic $g$ factors of the lowest-lying states of Pu$^{11+}$.}
\label{tab:systematics}
\begin{ruledtabular}
\begin{tabular}{llccccc}
\multirow{2}{*}{Configuration} & \multirow{2}{*}{State} & \multicolumn{2}{c}{$\Theta$} & $\alpha$ & \multicolumn{2}{c}{$g$} \\
\cmidrule(lr){3-4}\cmidrule(lr){5-5}\cmidrule(lr){6-7}
&& FSCC & CI+MBPT & FSCC & FSCC & CI+MBPT \\
\hline
\noalign{\vskip 0.5ex}
$[\mathrm{Hg}]\,6p_{1/2}^2\,5f_{5/2}$ & $^2F_{5/2}^\mathrm{o}$ & $-0.220$ & $-0.253$ & 1.92 & 0.849 & 0.849 \\[0.5ex]
$[\mathrm{Hg}]\,6p_{1/2}^2\,6p_{3/2}$ & $^2P_{3/2}^\mathrm{o}$ & $-0.406$ &$ -0.413$ & 2.06 & 1.375 & 1.381 \\[0.5ex]
$[\mathrm{Hg}]\,6p_{1/2}^2\,5f_{7/2}$ & $^2F_{7/2}^\mathrm{o}$ & $-0.245$ & $-0.275$ & 1.90 & 1.146 & 1.147 \\
\end{tabular}
\end{ruledtabular}
\end{table*}

\subsection{Zeeman shifts}

The calculated $g$ factors of the ground, clock, and logic states are reported in Table~\ref{tab:systematics}. The differential first-order Zeeman shift of the clock transition in a magnetic field $B$ is
\begin{equation}\label{eq:differential_zeeman_shift}
\Delta\nu_{\mathrm{Z}}^{(1)} = \frac{\mu_{\mathrm{B}}B}{h} \left( g_{J,\mathrm{e}} \, M_{J,\mathrm{e}} - g_{J,\mathrm{g}} \, M_{J,\mathrm{g}} \right),
\end{equation}
where $g_{J,\mathrm{e}}$ and $g_{J,\mathrm{g}}$ are the $g$ factors of the excited and ground states, respectively, and $M_{J,\mathrm{e}}$ and $M_{J,\mathrm{g}}$ are their magnetic quantum numbers. Since this shift is odd in $M_J$, it cancels when the frequencies of the transitions $M_{J,\mathrm{g}} \to M_{J,\mathrm{e}}$ and $-M_{J,\mathrm{g}} \to -M_{J,\mathrm{e}}$ are averaged~\cite{kozlov18rmp}.

The quadratic (second-order) Zeeman shift arises from the magnetic-field-induced mixing of an atomic state with other electronic states. Unlike the linear Zeeman shift, it depends quadratically on the magnetic-field strength and is invariant under reversal of the magnetic quantum number $M_J$. Consequently, it cannot generally be canceled by averaging over symmetric Zeeman components. However, the absence of hyperfine structure precludes magnetic-field-induced mixing between closely spaced hyperfine levels. Moreover, the large energy separations between magnetically coupled electronic states, characteristic of HCIs, are expected to strongly suppress the quadratic Zeeman shift~\cite{BerDzuFla12}.

\section{Sensitivity to new physics}

Table~\ref{tab:BSM_sensitivity} presents the calculated relative sensitivity of the clock transition in Pu$^{11+}$ to variations in $\alpha$, quantified by the sensitivity coefficient $K$, together with the reduced matrix elements $\langle J \| T^{(2)} \| J\rangle$ (in a.u.) for the ground and clock states. For comparison, we also present these parameters for the other proposed HCI clock transitions and for the existing Ca$^+$ and Yb$^+$ atomic clocks. The sensitivity of the Pu$^{11+}$ clock transition to variations in the fine-structure constant is of the same order of magnitude as that of the two clock transitions in Pr$^{9+}$, but is significantly lower than that of clock transitions in californium ions. On the other hand, the sensitivity of the Pu$^{11+}$ ground state to violations of local Lorentz invariance is comparable in magnitude to that of the ground states of Cf$^{15+}$ and Cf$^{17+}$. We expect the somewhat lower sensitivity of the proposed clock to be offset by its significant experimental advantages.

\begin{table*}[htb]
\caption{Relative sensitivity to variations in the fine-structure constant ($K$) and reduced matrix elements ($\langle J \| T^{(2)} \| J\rangle$, a.u.) for Pu$^{11+}$, other highly charged ion clock candidates, and currently operating ion-based atomic clocks considered in the context of searches for new physics. The sensitivity coefficient $K$ is given for the transition between each listed level and the corresponding ground state.}
\label{tab:BSM_sensitivity}
\centering
\begin{ruledtabular}
\begin{tabular}{lllccr}
Ion & Configuration & State & $K$ & $ \langle J \| T^{(2)} \| J\rangle $ & Reference \\
\hline
\noalign{\vskip 0.5ex}
Pu$^{11+}$ & $6p_{1/2}^2\,5f_{5/2}$ & $^2F_{5/2}^{\mathrm{o}}$ (Ground state) & & \phantom{$-0$}84.3\phantom{0} & This work \\[0.5ex]
& $6p_{1/2}^2\,6p_{3/2}$ & $^2P_{3/2}^{\mathrm{o}}$ & $-15.6$\phantom{0} & \phantom{$-0$}41.0\phantom{0} & This work \\[0.5ex]
& & & $-15$\phantom{.00} & & \cite{DzuFla24}\\[1.5ex]
& $6p_{1/2}^2\,5f_{7/2}$ & $^2F_{7/2}^{\mathrm{o}}$ & \phantom{$-0$}1.49 & \phantom{$-0$}96.2\phantom{0} & This work \\
& & & \phantom{$-0$}1.5\phantom{0} &  & \cite{DzuFla24}\\[0.5ex]

Pr$^{9+}$ & $5p\,4f$ & $^3G_3$ & \phantom{$-0$}6.32 & \phantom{$-0$}74.2\phantom{0} & \cite{BekBorHar19} \\[0.5ex]
& $5p\,4f$ & $^3F_2$ & \phantom{$-0$}5.28 & \phantom{$-0$}57.8\phantom{0} & \cite{BekBorHar19} \\[1.5ex]
Cf$^{15+}$ & $5f\,6p^2$ & $^2F^\mathrm{o}_{5/2}$ (Ground state) & & \phantom{--}112\phantom{.00} & \cite{ShaOzeSaf18} \\[0.5ex]
& $5f^2\,6p$ & $^4I_{9/2}^{\mathrm{o}}$ & \phantom{--}57\phantom{.00} & & \cite{DzuSafSaf15} \\[1.5ex]
Cf$^{17+}$ & $5f$ & $^2F^{\mathrm{o}}_{3/2}$ (Ground state) & & \phantom{--}144\phantom{.00} & \cite{ShaOzeSaf18} \\[0.5ex]
& $6p$ & $^2P^{\mathrm{o}}_{1/2}$ & $-48$\phantom{.00} & & \cite{BerDzuFla12a} \\[1.5ex]
Ca$^{+}$ & $3d$ & $^2D_{3/2}$ & & \phantom{$-00$}7.09 & \cite{PruRamPor15} \\[0.5ex]
& $3d$ & $^2D_{5/2}$ & \phantom{$-0$}0.15 & \phantom{$-00$}9.25 & \cite{YuSah24,PruRamPor15} \\[1.5ex]
Yb$^{+}$ & $4f^{14}\,5d$ & $^2D_{3/2}$ & \phantom{$-0$}0.97 & \phantom{$-00$}9.96 & \cite{FlaDzu09,DzuFlaSaf16} \\[0.5ex]
& $4f^{14}\,5d$ & $^2D_{5/2}$ & \phantom{$-0$}1.03 & \phantom{$-0$}12.08 & \cite{FlaDzu09,DzuFlaSaf16}  \\[0.5ex]
& $4f^{13}\,6s^2$ & $^2F^{\mathrm{o}}_{7/2}$ & \phantom{0}$-5.95$ & $-135.2$\phantom{0} & \cite{FlaDzu09,DzuFlaSaf16} \\
\end{tabular}
\end{ruledtabular}
\end{table*}
 
\section{Detection scheme}

\begin{figure}[t]
\includegraphics[width=0.45\textwidth]{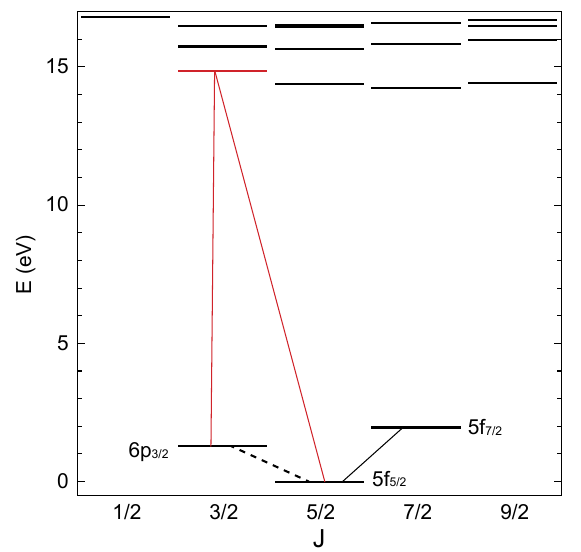}
\caption{Grotrian diagram for the low-lying levels in Pu$^{11+}$. Solid vertical lines represent allowed M1 transitions that could be seen in EBIT spectra. The red $J = 3/2$ level is strongly mixed between $6p_{1/2}\,6p_{3/2}^2$ and $6p_{1/2}\,6p_{3/2}\,5f_{5/2}$ configurations, which allows relatively strong M1 transitions to both the ground and clock states and therefore the determination of the clock transition energy (dashed line) by Ritz-Rydberg combination.}
\label{fig:Grotrian}
\end{figure}

Despite their high accuracy, the theoretical predictions presented above are not sufficiently precise to enable direct identification of the clock transition using laser spectroscopy. We therefore propose a scheme based on the Ritz--Rydberg combination to measure the frequency of this extremely weak transition. Our calculations support the use of EUV spectroscopy to identify the clock transition in plutonium ions formed and trapped in an EBIT. Aside from the ground, clock, and logic levels already discussed, the next-lowest states involve an excitation from the $6p_{1/2}$ subshell into the $6p_{3/2}$ and $5f$ orbitals (see Fig.~\ref{fig:Grotrian}). These states can exhibit strong mixing between the $6p_{1/2}\,6p_{3/2}^2$ and $6p_{1/2}\,6p_{3/2}\,5f_{5/2}$ configurations; the former allows for strong M1 transitions to the clock state, while the latter connects to the ground state. The clock transition energy is then determined by the difference. It is conceptually similar to the experimental transition extraction in Pr$^{9+}$~\cite{BekBorHar19}, except here the upper level belongs to entirely different configurations at much higher energy, around 15~eV and within the spectral range of available EUV spectrometers.

Given that the clock and ground states are both odd parity, one may also consider the use of Ritz--Rydberg combinations via E1 transitions to even states. However, the lowest even levels in Pu$^{11+}$ ($6p^2_{1/2}\,5d$) are around 35~eV above the ground state, which is even more challenging for accurate spectroscopy.

We have carried out CI+MBPT calculations of the energies and rates of the M1 transitions from the EUV levels to the clock and ground states (see Table~\ref{tab:my_label}), confirming that several levels have detectable transition rates to both, for example, the 14.87~eV level with $J = 3/2$ that is highlighted in Fig.~\ref{fig:Grotrian}. Moreover, there are several higher levels with this property, so an experiment may observe several pairs of lines with a fixed energy separation corresponding to the clock transition energy---a ``smoking gun'' assuring that the levels have been unambiguously identified.

\begin{table}[hbt]
\caption{Calculated energies (eV) of odd levels stemming from the $6p_{1/2}\,6p_{3/2}^2$, $6p_{1/2}\,6p_{3/2}\,5f$, and $6p_{1/2}\,5f^2$ configurations, along with the ground, clock, and logic states (first three rows). All levels with calculated energies below 17~eV are shown. For $J = 3/2$ and $5/2$ states, we also report the degeneracy-weighted M1 Einstein coefficients, $gA^\mathrm{M1}_\mathrm{ground}$ and $gA^\mathrm{M1}_\mathrm{clock}$ (in s$^{-1}$), corresponding to the transitions to the ground state ($6p_{1/2}^2\,5f_{5/2}$) and the clock state ($6p_{1/2}^2\,6p_{3/2}$), respectively.}
\label{tab:my_label}
\centering
\begin{ruledtabular}
\begin{tabular}{ccrr}
$J$ & Energy (eV) & $g A^\mathrm{M1}_\mathrm{ground}$ & $g A^\mathrm{M1}_\mathrm{clock}$ \\
\hline
\noalign{\vskip 0.5ex}
5/2 & \phantom{0}0.0\phantom{0} \\
3/2 & \phantom{0}1.3\phantom{0} & 0.086 \\
7/2 & \phantom{0}2.0\phantom{0} & 410 \\
7/2 & 14.25 \\
5/2 & 14.37 & 100000 & 3000 \\
9/2 & 14.41 \\
3/2 & 14.87 & 27000 & 42000 \\
5/2 & 15.64 & 7900 & 900 \\
3/2 & 15.74 & 57000 & 5500 \\
7/2 & 15.83 \\
9/2 & 15.98 \\
5/2 & 16.44 & 1900 & 5300 \\
9/2 & 16.48 \\
3/2 & 16.48 & 4800 & 62000 \\
5/2 & 16.52 & 4.8 & 5.6 \\
7/2 & 16.58 \\
9/2 & 16.71 \\
1/2 & 16.80 \\
\end{tabular}
\end{ruledtabular}
\end{table}

\section{Conclusions}

Our theoretical investigations confirm Pu$^{11+}$ as a promising candidate for a highly charged ion optical clock. The combination of a narrow clock transition at a convenient optical wavelength, an effectively closed logic transition, the availability of long-lived spin-zero isotopes, and low sensitivity to systematic effects offers significant advantages over many previously proposed HCI clocks. These favorable properties, together with the high sensitivity to variation of the fine-structure constant and violation of local Lorentz invariance, make Pu$^{11+}$ particularly attractive for precision tests of fundamental physics.

Experimental investigations are now needed to validate our predictions and assess the full potential of this system for precision metrology. A first step would be the determination of the clock transition frequency through EUV spectroscopy in an EBIT using the scheme proposed in this work, followed by direct observation and high-resolution spectroscopic characterization of the clock transition. We note that our proposed scheme to determine clock transition energies from EUV spectra could be adapted for other systems under investigation, including those based on highly charged californium ions.

\section*{Acknowledgments}

We would like to thank the Center for Information Technology of the University of Groningen for their support and for providing access to the Hábrók high-performance computing cluster. A.B.~and E.E.~are grateful for the support of the UNSW Gordon Godfrey fellowship and for the hospitality of J.B. We also thank Jos\'e Crespo L\'opez-Urrutia, Piet Schmidt, and Lukas Spie{\ss} for helpful discussions.

\appendix

\section{Electric quadrupole moments of atomic ions: formalism and calculation within the FSCC framework}

The electric multipole moments of an atom or molecule are uniquely determined by its internal charge distribution.
If the external electric field does not perturb the charge distribution, its interaction with the field is fully determined by the multipole moments of the unperturbed system. In this case, the electrostatic interaction energy $U$ between the system charge distribution $\rho(\bm{r})$---where $\rho(\bm{r})=\rho^\text{nuc}(\bm{r})+\rho^\text{elec}(\bm{r})$ includes both nuclear and electronic contributions---and a static external electric field $\bm{E}=-\bm{\nabla}\Phi$ is given by
\begin{equation}\label{eq:U-complete}
U = \int \rho(\bm{r}) \, \Phi(\bm{r}) \, d^3r.
\end{equation}

When the electric potential $\Phi(\bm{r})$ varies slowly over the region where the charge distribution is non-negligible, it may be expanded in a Taylor series about a suitably chosen reference point $\bm{R}$ within this region \cite{jackson3rded}. In this case, Eq.~\eqref{eq:U-complete} can be written as
\begin{equation}\label{eq:U-multip-primit}
U = q \, \Phi(\bm{R})
- \bm{p}\cdot\bm{E}(\bm{R})
- \frac{1}{2}\sum_{i,j} Q_{ij}\frac{\partial E_j(\bm{r})}{\partial r_i}\Bigr|_{\bm{r}=\bm{R}}
+\,\dots.
\end{equation}
This expansion makes explicit how the electric multipole moments couple to the external field: the total charge $q$ couples to the scalar potential $\Phi(\bm{R})$ at the reference position $\bm{R}$, the intrinsic dipole moment $\bm{p}$ to the external field $\bm{E}(\bm{R})$ evaluated at $\bm{R}$, and the rank-2 primitive Cartesian quadrupole moment tensor---whose elements are $Q_{ij}$---to the field gradient evaluated at $\bm{R}$. The sums in the third term on the right-hand side of Eq.~\eqref{eq:U-multip-primit} run over the Cartesian components $x$ ($=r_x$), $y$ ($=r_y$), and $z$ ($=r_z$). Note that, in general, the tensor elements $Q_{ij}$ depend on the choice of origin, unless the quadrupole moment is the lowest non-vanishing multipole moment in the expansion.

Furthermore, in Eq.~\eqref{eq:U-multip-primit}, the electrostatic potential $\Phi$ and the Cartesian components of the electric field are related by
\begin{equation}
E_j(\bm{r}) = - \frac{\partial \Phi(\bm{r})}{\partial r_j},
\end{equation}
while the permanent dipole moment $\bm{p}$ and the elements of the primitive Cartesian quadrupole tensor $Q_{ij}$ are defined as
\begin{align}\label{eq:dipole-quadrupole}
\bm{p} &= \int \bm{r} \, \rho(\bm{r}) \, d^3r \nonumber \\
Q_{ij} &= \int  r_i r_j \, \rho(\bm{r}) \, d^3r.
\end{align}

A quantum-mechanical system in a stationary nondegenerate state with definite parity has no permanent electric dipole moment \cite{Griffiths-IQM,BetheSalpeter,LandauLifshitz-QM,Sandars68}.
Consequently, the second term in Eq.~\eqref{eq:U-multip-primit} vanishes in such a state.

Since the isotropic part of the primitive quadrupole tensor does not contribute to the interaction energy in a region free of external charges, it is convenient to introduce the \textit{traceless} quadrupole tensor $\bm{\Theta}$ by subtracting the spherical contribution, equal to one third of the trace of $\bm{Q}$. The Cartesian components of $\bm{\Theta}$ are then given by
\begin{align}\label{eq:Thetaij}
\Theta_{ij} &= \frac{3}{2} \left(Q_{ij}-\frac{1}{3} \, \delta_{ij} \sum_{k=x,y,z}Q_{kk}\right) \nonumber \\
&= \int \frac{1}{2} \left( 3r_i r_j - r^2 \delta_{ij} \right) \, \rho(\bm{r}) \, d^3r,
\end{align}
where $\delta_{ij}$ denotes the Kronecker delta. The components of this tensor are the quantities reported in the present work.

To express Eq.~\eqref{eq:U-multip-primit} in terms of $\Theta_{ij}$, one may equivalently add to the quadrupole term the quantity 
$\frac{1}{6} \, \mathrm{Tr}(\bm{Q}) \, \bm{\nabla}\cdot\bm{E}\Bigr|_{\bm{r}=\bm{R}}$, which does not change $U$ because $\bm{\nabla}\cdot\bm{E}=0$ in the region where the charge distribution is non-negligible (i.e., the sources of the external field are located far from this region)~\cite{jackson3rded}. The electrostatic interaction energy can then be written as
\begin{equation}\label{eq:U-multip}
U = q \, \Phi(\bm{R})
- \frac{1}{3}\sum_{i,j} \Theta_{ij}\frac{\partial E_j(\bm{r})}{\partial r_i}\Bigr|_{\bm{r}=\bm{R}}+\,\dots
\end{equation}

\subsection{Application to Atomic Systems}

For atoms, it is convenient to choose the nuclear center as the reference point $\bm{R}$ and to place it at the origin of coordinates when performing the multipole expansion of Eq.~\eqref{eq:U-multip}. Moreover, if the nuclear charge distribution $\rho^\text{nuc}(\bm{r})$ is assumed to be spherically symmetric, the quadrupole moment reduces to $\Theta_{ij}=\Theta^\text{elec}_{ij}$ since the nuclear contribution to the atomic electric quadrupole moment vanishes identically.

Furthermore, if the electronic charge distribution $\rho^\text{elec}(\bm{r})$ is cylindrically symmetric about the $z$ axis, the quadrupole tensor is diagonal, with components satisfying $\Theta_{xx}=\Theta_{yy}=-\Theta_{zz}/2$. Using the same condition on the external electric field introduced above, the quadrupole contribution $W$ to the interaction energy $U$ is then given by
\begin{equation}
W = - \frac{1}{3}\sum_{i,j} \Theta_{ij}\frac{\partial E_j(\bm{r})}{\partial r_i}\Bigr|_{\bm{r}=0}
  = - \frac{1}{2} \Theta_{zz}\frac{\partial E_z}{\partial z}\Bigr|_{\bm{r}=0}.
\end{equation}

Then, truncating the multipole expansion at the quadrupole term, Eq.~\eqref{eq:U-multip} reduces to
\begin{equation}\label{eq:U-multip-reduced}
U = q \, \Phi(0)
- \frac{1}{2} \Theta_{zz} \frac{\partial E_z(\bm{r})}{\partial z}\Bigr|_{\bm{r}=0}.
\end{equation}

The perturbing Hamiltonian describing the interaction between the atomic quadrupole moment and an external classical, static electric-field gradient is obtained by replacing the classical quadrupole moment with the corresponding quantum-mechanical operator. It can thus be written as
\begin{equation}\label{eq:Hquad}
\hat{H}^{\Theta}
= - \frac{1}{2} \hat{\Theta}_{zz} \, \varepsilon_z
= - \frac{1}{2} \left( -\frac{e}{2} \sum_a \left( 3z_a^2 - r_a^2 \right) \right) \varepsilon_z,
\end{equation}
where $\varepsilon_z = \frac{\partial E_z(\bm{r})}{\partial z}\Bigr|_{\bm{r}=0}$ is the external electric-field gradient, which is independent of the electronic coordinates. The expectation values of the components of the traceless quadrupole tensor $\bm{\Theta}$ are obtained by evaluating the corresponding one-body operator over the atomic electronic state. Since each electron carries a charge $-e$, one obtains (see, for instance, pp.~23--30 of Ref.~\cite{Blatt-Weisskopf})
\begin{widetext}
\begin{equation}\label{eq:Thetaij-mean-value}
\Theta_{ij}(J,M) = -\frac{e}{2} \, \left\langle \alpha,J,M \left| \sum_a \left(3r_{a,i} r_{a,j} - r_a^2 \delta_{ij}\right) \right| \alpha,J,M \right\rangle,
\end{equation}
\end{widetext}
where $e>0$ is the elementary charge, $a$ runs over the electrons, and $| \alpha,J,M \rangle$ denotes an atomic state with total electronic angular momentum $J$ and its projection $M$ along the $z$ axis. The label $\alpha$ represents the additional quantum numbers required to specify the electronic state.

For $J=0$ and $J=1/2$, all components of the traceless quadrupole tensor vanish, $\Theta_{ij}(J,M)=0$~\cite{LandauLifshitz-QM}. This follows from the Wigner--Eckart theorem, since a rank-2 tensor operator has vanishing diagonal matrix elements within a state of total angular momentum $J < 1$. More generally, for $J \geq 1$,
\begin{equation}\label{eq:thetazzJM}
\Theta_{zz}(J,M) = \frac{3M^2-J(J+1)}{J(2J-1)} \; \Theta , 
\end{equation}
where $\Theta \equiv \Theta_{zz}(J,J)$ is the electronic quadrupole moment, corresponding to the stretched state with $M=J$.

If the multipole expansion is instead expressed in spherical harmonics $Y_{lm}(\theta,\phi)$, the spherical multipole moments of the electronic charge distribution are defined as~\cite{jackson3rded,Edmonds1957}
\begin{equation}\label{eq:qlm-spherical}
q_{lm}(J,M) = -e \, \left\langle \alpha,J,M \left|
\sum_a r_a^l Y^*_{lm}(\theta_a,\phi_a)
\right| \alpha,J,M \right\rangle,
\end{equation}
Using the definitions of the Cartesian and spherical quadrupole moments, one finds the following relation between the corresponding $m=0$ components of the two representations:
\begin{equation}
q_{20}(J,M) = \sqrt{\frac{5}{4\pi}} \, \Theta_{zz}(J,M),
\end{equation}
and, in particular, for the stretched state ($M=J$),
\begin{equation}
q_{20}(J,J) = \sqrt{\frac{5}{4\pi}} \, \Theta_{zz}(J,J) = \sqrt{\frac{5}{4\pi}} \, \Theta.
\end{equation}

\subsection{Notes on the calculation of quadrupole moments in DIRAC-25.0}

To compute $\Theta_{zz}(J,M)$ with DIRAC-25.0~\cite{DIRAC25}, we used the dimensionless one-electron operator \texttt{ZZTHETA}, defined as
\begin{equation}\label{eq:Qdirac}
\texttt{ZZTHETA}
\; \longrightarrow \;
\hat{\Theta}^\texttt{DIRAC}_{zz} (a)
= -\frac{3z_a^2-r_a^2}{2a_0^2}
= \frac{1}{ea_0^2}\hat{\Theta}_{zz} (a),
\end{equation}
where $a$ labels the electrons and $a_0$ is the Bohr radius. The corresponding many-electron operator is understood as the sum over all electrons.

According to Eqs.~\eqref{eq:Thetaij-mean-value} and \eqref{eq:Qdirac}, the atomic quadrupole moment can be obtained from the expectation value of the $\texttt{ZZTHETA}$ operator, provided that the Hellmann--Feynman theorem applies, as is the case for exact wave functions and variationally optimized wave functions. Thus,
\begin{equation}
\Theta_{zz}(J,J) = e a_0^2 \, \left\langle \alpha,J,J \left| \hat{\Theta}^\texttt{DIRAC}_{zz} \right| \alpha,J,J \right\rangle.
\end{equation}
Here, $\hat{\Theta}^\texttt{DIRAC}_{zz}$ is a many-electron operator corresponding to the one-electron operator defined in Eq.~\eqref{eq:Qdirac}, with its first-quantized representation given by the sum over all electrons. For non-variational correlated methods, such as coupled cluster (CC) and Fock-space coupled cluster (FSCC), the quadrupole moment should instead be obtained using the finite-field approach or an appropriate energy-derivative formalism.

\subsection{Comparison with previous calculations}

To illustrate the conventions adopted in this work, we compare our traceless electric quadrupole moments with previously reported values for selected atomic ions and neutral atoms. Our results were obtained using Eq.~\eqref{eq:Thetaij-mean-value} within the four-component Dirac--Coulomb relativistic Fock-space coupled-cluster singles and doubles (FSCC-SD) framework, as implemented in DIRAC-25.0. The calculations employed the finite-field approach, using electric-field strengths of $\pm10^{-6}$~a.u., and the v4z basis set.

The FSCC calculations employed different closed-shell reference systems and Fock-space sectors, depending on the electronic states under consideration. For Ni$^{12+}$, an 18-electron reference and the $(2,0)$ sector were used, with a model space comprising six ungerade spinors, to describe the $^3P_2$ state. The same reference size and model-space symmetry and size were used for Ca$^+$, but in the $(0,1)$ sector, to describe the $3d\,{}^2D_{3/2}$ and $3d\,{}^2D_{5/2}$ states; in this case, the model space comprised twelve gerade spinors. For Zr$^{6+}$, Pd$^{12+}$, and Ag$^{13+}$, the calculations employed 36-electron references, the $(2,0)$ sector, and model spaces comprising six ungerade spinors. The same computational setup was adopted for Te and I$^+$, using 54-electron references, and for Po, using an 86-electron reference. Finally, Ba$^+$ was treated using a 54-electron reference and the $(0,1)$ sector, with a model space comprising twelve gerade spinors, to describe the $3d\,{}^2D_{3/2}$ state.

The virtual orbital energy range was restricted to $-1000$ to $1000~E_\mathrm{h}$ in all cases, except for Po, for which a narrower range of $-100$ to $100~E_\mathrm{h}$ was adopted owing to the substantially higher computational cost. Although these choices were intended to yield reasonably converged results, basis-set and active-space convergence (with respect to the number of correlated electrons and virtual orbitals) were not investigated systematically. Therefore, the reported values should not be regarded as high-precision quadrupole moments. The resulting quadrupole moments are presented in Table~\ref{tab:quadrupole_comparison}.

\begin{table}[h]
\centering
\caption{Electric quadrupole moments $\Theta \; (=\Theta_{zz}(J,J))$ in
units of $ea_0^2$. Literature values are given according
to the conventions adopted in the corresponding references.}
\label{tab:quadrupole_comparison}
\begin{ruledtabular}
\begin{tabular}{lllcc}
System & Configuration & State & This work & Literature \\
\hline
Ni$^{12+}$ & $[\mathrm{Ne}]\,3s^2\,3p^4$ & $^3P_2$ & $-0.073$ & $+0.1465\phantom{(0)}$~\phantom{0}\cite{Yu2018}\\[1ex]
Ca$^+$ & $[\mathrm{Ar}]\,3d$ & $^2D_{3/2}$ & $-1.370$ & $+1.338\phantom{(00)}$~\cite{Sur2006}\\
& & & & $+1.338\phantom{(00)}$~\cite{Itano2006}\\
& & & & $+1.289(11)$~\cite{Jiang2008}\\[0.5ex]
& $[\mathrm{Ar}]\,3d$ & $^2D_{5/2}$ & $-1.962$ & $+1.916\phantom{(00)}$~\cite{Sur2006}\\
& & & & $+1.917\phantom{(00)}$~\cite{Itano2006}\\
& & & & $+1.819\phantom{(00)}$~\cite{Sahoo2006}\\
& & & & $+1.849(17)$~\cite{Jiang2008}\\
& & & & $+1.83(1)\phantom{00}$~\cite{Roos2006}\\[1ex]
Zr$^{6+}$ & $[\mathrm{Ar}]\,3d^{10}\,4s^2\,4p^4$ & $^3P_2$ & $-0.233$ & $+0.23\phantom{(000)}$~\cite{Allehabi2022}\\[1ex]
Pd$^{12+}$ & $[\mathrm{Ar}]\,3d^{10}\,4s^2\,4p^4$ & $^3P_2$ & $-0.084$ & $+0.167\phantom{(00)}$~\phantom{0}\cite{Yu2018}\\[1ex]
Ag$^{13+}$ & $[\mathrm{Ar}]\,3d^{10}\,4s^2\,4p^4$ & $^3P_2$ & $-0.072$ & $+0.1382\phantom{(0)}$~\phantom{0}\cite{Yu2018}\\[1ex]
Te & $[\mathrm{Kr}]\,4d^{10}\,5s^2\,5p^4$ & $^3P_2$ & $-1.224$ & $+1.22\phantom{(000)}$~\cite{Allehabi2022}\\
& & & & $-2.58\phantom{(000)}$~\cite{Kozlov2014}\\[1ex]
I$^+$ & $[\mathrm{Kr}]\,4d^{10}\,5s^2\,5p^4$ & $^3P_2$ & $-0.798$ & $-1.64\phantom{(000)}$~\cite{Kozlov2014}\\[1ex]
Ba$^+$ & $[\mathrm{Xe}]\,5d$ & $^2D_{3/2}$ & $-2.333$ & $+2.309\phantom{(00)}$~\cite{Sur2006}\\
& & & & $+2.297\phantom{(00)}$~\cite{Itano2006}\\
& & & & $+2.32\phantom{(000)}$~\cite{Sahoo2006}\\
& & & & $+2.256(11)$~\cite{Jiang2008}\\[0.5ex]
& $[\mathrm{Xe}]\,5d$ & $^2D_{5/2}$ & $-3.435$ & $+3.382\phantom{(00)}$~\cite{Sur2006}\\
& & & & $+3.379\phantom{(00)}$~\cite{Itano2006}\\
& & & & $+3.42\phantom{(000)}$~\cite{Sahoo2006}\\
& & & & $+3.319(15)$~\cite{Jiang2008}\\[1ex]
Po & $[\mathrm{Xe}]\,4f^{14}\,5d^{10}\,6s^2\,6p^4$ & $^3P_2$ & $-0.640$ & $-1.34\phantom{(000)}$~\cite{Kozlov2014}\\
\end{tabular}
\end{ruledtabular}
\end{table}

The comparison reveals apparent discrepancies in both sign and magnitude, including differences by factors of approximately two. Importantly, our results are consistent with the theoretical framework and operator conventions adopted in this work. The discrepancies observed when comparing our values with those reported by other authors, and in some cases even among results from different references, can be traced, at least in part, to differences in the definitions of the electric quadrupole moment and the corresponding Hamiltonian describing its interaction with an external electric field. In particular, different conventions may be adopted for the sign of the electronic contribution and for the inclusion of a factor of $1/2$ in either the quadrupole operator or the interaction Hamiltonian. Consequently, the quantity denoted by $\Theta$ does not necessarily represent the same physical or mathematical definition across the different references. A meaningful comparison of numerical values therefore requires first establishing the precise operator and Hamiltonian conventions employed in each work.

\bibliographystyle{apsrev4-2}
\bibliography{PuHCI}

\end{document}